\documentclass[%
 reprint,
 amsmath,amssymb,
 aps,
pra,
]{revtex4-2}

\usepackage{graphicx}
\usepackage{dcolumn}
\usepackage{bm}
\usepackage{upgreek}

\begin{document}

\preprint{APS/123-QED}

\title{Noise analysis of bimodal {S}tokes communications}

\author{Ayman F. Abouraddy}
\email{raddy@creol.ucf.edu}
\author{Bahaa E. A. Saleh}%
\affiliation{CREOL, The College of Optics \& Photonics, University of Central Florida, Orlando, Florida 32816, USA}%

\date{\today}

\begin{abstract}
Stokes communications (S-Comm) makes use of partially coherent light supported by a finite number of modes (or structured coherence) to encode $\mathcal{O}(N^{2})$ independent data streams in an $N$-mode optical channel, such as an $N$-mode multimode fiber, $N$ single-mode fibers, or $N$~orthogonal modes in free space. Each data stream is encoded in one of the Stokes parameters associated with the coherence matrix characterizing such a field. For example, in the case of bimodal S-Comm, three data streams can be encoded in a two-mode optical field. Because the information is encoded in the statistical correlations between random optical modes, the noise characteristics of S-Comm are expected to be significantly different from those in conventional optical communication schemes. We investigate here the noise properties of bimodal S-Comm in which three data streams are encoded in three Stokes parameters and multiplexed into two modes via the appropriate unitary transformations, with the inverse operations applied at the receiver and data recovered through differential detection. We analyze the impact of field fluctuations intrinsic to partially coherent light. Specifically, we examine three distinct models for the noise in the optical field: a thermal-noise model, a phase-noise model, and a laser model incorporating independent amplitude and phase noise. We also examine the impact of additive noise in the optical channel and evaluate the signal-to-noise-ratio. Crucially, we find that time-averaging over the duration of a bit, when it exceeds the source coherence time, increases the signal-to-noise ratio linearly. These results lay the foundation for analyzing the performance of S-Comm systems in terms of the information capacity and bit-error rate.
\end{abstract}

\maketitle


\section{\textbf{Introduction}}

Legacy optical communication systems employ incoherent light, in which each data stream is encoded in its intensity via on-off keying and transmitted over an optical fiber. Utilizing this approach, two independent data streams may be multiplexed and conveyed over a two-mode optical channel; e.g., two single-mode fibers, a two-mode fiber, two polarization modes over a single-mode fiber, or two orthogonal spatial modes in free space. The degree of coherence of the source plays no direct role in the communications scheme. Consequently, a coherent laser can be exploited for the same purpose. We recently introduced a novel communications strategy \cite{Abouraddy26JOSAA1} in which \textit{three} independent data streams are encoded in the modal Stokes parameters of two-mode partially coherent light \cite{Abouraddy19Optica,Halder21OL,Abouraddy26AOP} transmitted over a two-mode optical channel. Here, the partial coherence of the optical source is a resource we harness to increase the number of encoded data streams in a fixed number of modes. The crucial feature of this scheme -- which we have called `Stokes communications' (S-Comm) -- is that the data streams are `shared' between the two modes, and by exploiting the statistical correlations between their random fluctuations. Encoding and multiplexing the three signals into two modes at the transmitter, and demultiplexing and decoding them at the receiver, are accomplished using suitable unitary transformations. The three data streams are then recovered at the receiver via differential intensity measurements. We have also extended this S-Comm framework to multimodal systems, enabling the transmission of $N_{\mathrm{D}}= N_{\mathrm{f}}^{2}-1$ data streams through an $N_\textrm{f}$-mode channel by modulating the generalized modal Stokes parameters \cite{Kimura03PLA,Bertlmann08JPA} for $N_{\mathrm{f}}$-mode partially coherent light \cite{Abouraddy26JOSAA2}.

We refer to partially coherent optical fields supported by a finite number of modes \cite{Gori06OL,Abouraddy17OE,Okoro17Optica,Harling22OE,Harling23JO,Harling24PRA,Harling24PRA2,Harling25APLP} as `structured coherence' \cite{Abouraddy26AOP,Abouraddy26OPN}. Implementing unitary transformations on structured coherence for bimodal and multimodal S-Comm requires a scalable photonic platform in which interferometric stability is ensured. This can be accomplished in programmable photonic integrated circuits \cite{Capmany20Book,Bogaerts20Nature}. On-chip processing of 
structured coherence has been recently demonstrated  
\cite{Hashemi26arxivTwoMode,Hashemi26arxiv4Modes,Hashemi26OL,Hashemi26LPR3modes,Miller25Optica,roques2024Light,Mor26arxiv,Hashemi26Diagonalization}, which suggests that S-Comm may be seamlessly integrated into existing optical communication networks. We have recently reported a first experimental demonstration of bimodal S-Comm that emphasizes a particular aspect of it: secure information transfer enabled by `delocalizing' the bits and sharing each data stream between a pair of modes \cite{Shiri26SCommExp}. Each mode is assigned to a different single-mode fiber, which is routed separately from the S-Comm transmitter to the S-Comm receiver. This indicates the potential utility of S-Comm in a variety of novel communications applications, and -- more generally -- points to be the utility of structured coherence in optical information processing.


It is thus critical to carry out an analysis of noise in S-Comm to compare its performance to that of conventional communication systems. This is particularly important because the fluctuations intrinsic to partially coherent light are the resource exploited in S-Comm. Moreover, distinct sources of structured coherence can be exploited in S-Comm; e.g., thermal light, phase-modulated laser light, or phase- and amplitude-modulated laser light. While all such sources are useful in implementing the S-Comm protocol, it is nevertheless to be expected that they will yield different noise characteristics. Towards this goal, it is useful to note that the Stokes parameters of two-mode partially coherent light are directly related to the coherence matrix, whose elements are second-order moments of the random optical fields utilized \cite{Mandel65RMP,Wolf07Book,Gbur10PO,Korotkova20PO,Abouraddy26AOP}. For thermal light, higher-order moments do not carry additional information because they are fully determined by second-order moments under circular Gaussian statistics \cite{Mandel65RMP}. However, higher-order moments play a crucial role in determining photon statistics and noise in a communication system \cite{Saleh78}.

\begin{figure*}[t!]
\centering
\includegraphics[width=17cm]{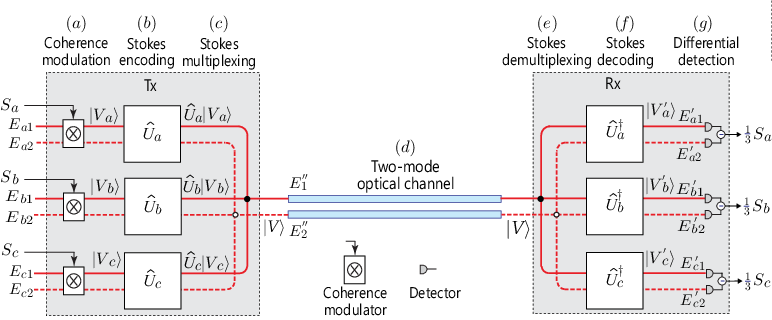}
\caption{Configuration of a bimodal S-Comm system. (a-c) S-COmm transmitter (TX); (d) the two-mode optical channel; and (e-g) S-Comm receiver (RX). (a) Coherence modulation. Three data streams $S_{a}$, $S_{b}$, and $S_{c}$ are encoded into three pairs of random, statistically independent modes (bimodes) via coherence modulators to produce coherence-modulated bimodes $|V_{\ell}\rangle$, $\ell=a,b,c$ \cite{Abouraddy26JOSAA1,Shiri26SCommExp}. (b) Stokes encoding. Each coherence modulated bimode $|V_{\ell}\rangle$ traverses a unitary $\hat{U}_{\ell}$ to yields a new Stokes-encoded bimode $\hat{U}_{\ell}|V_{\ell}\rangle$. (c) Stokes multiplexing. The three Stokes-encoded bimodes are combined into a single bimode $|V\rangle$. (d) The Stokes-multiplexed bimode is transmitted over a two-mode optical channel. (e) Stokes demultiplexing. Three copies of received bimode $|V\rangle$ are prepared. (f) Stokes decoding. Each copy of $|V\rangle$ traverses an inverse unitary $\hat{U}_{\ell}^{\dagger}$ to yield Stokes-decoded bimodes $\hat{U}_{\ell}^{\dagger}|V\rangle$. (g) Differential detection. The intensities of the two modes underpinning each Stokes-decoded bimode are recorded and their difference $\Delta_{\ell}\propto S_{\ell}$ is obtained, thereby retrieving the transmitted data streams and concluding the S-Comm protocol.}
\label{fig:SCommSystem}
\end{figure*}

In this paper, we provide an analysis of the noise in bimodal S-Comm. We establish a statistical model for the S-Comm transmitter and receiver that enables us to evaluate the mean and variance of the optical signals at each step of the S-Comm protocol. Rather than describing the S-Comm system via coherence matrices as we did in our previous work \cite{Abouraddy26JOSAA1,Abouraddy26JOSAA2}, we instead cast the system in terms of random optical fields operated on by unitary transformations (or `unitaries' hereon for simplicity). Within this formulation, the fields at the output of the S-Comm receiver are superpositions of the mutually uncorrelated fields at the S-Comm transmitter input, from which we obtain the variance of the detected optical signals. Remarkably, the noise statistics of the three recovered signals in bimodal S-Comm exhibit complementarity relations that reflect the geometry of the underlying two mode complex optical fields, which are reminiscent of well-known complementarity relationships for spin-$\tfrac{1}{2}$ particles in quantum mechanics \cite{Saleh25book}. We carry out this analysis for three different models of random, mutually uncorrelated fields that can be used as optical sources for S-Comm: a thermal-noise model, a random-phase model, and a laser model (that assumes uncoupled phase and amplitude fluctuations). Moreover, we investigate the effect of time-averaging on the signal variance. Because time-averaging does not change the signal mean but nevertheless reduces the variance, it therefore increases the signal-to-noise ratio. This indicates that the ratio of the data rate to the bandwidth of the optical source (or, equivalently, the ratio of the bit duration to the source coherence time) is a critical parameter in determining the performance of an S-Comm system. Furthermore, we analyze the signal-to-noise ratio arising from conventional additive noise in the optical channel. These results lay the foundations for calculating bit-error rates in S-Comm systems and thus benchmark their performance in comparison to conventional optical communication systems.

\section{Bimodal Stokes Communication}

A schematic of the bimodal S-Comm system is given in Fig.~\ref{fig:SCommSystem}. The S-Comm protocol is described in Refs.~\cite{Abouraddy26JOSAA1,Abouraddy26JOSAA2} in terms of the coherence matrices of pairs of modes (called bimodes \cite{Saleh25book}), their associated Stokes parameters, and the unitaries applied thereon. Since we are undertaking a study of noise resulting from random field fluctuations, we analyze the system here in terms of unitaries applied on random optical fields, rather than ensemble-averaged field-products forming the coherence matrices.  

\subsection{S-Comm transmitter}\label{transmitter}

\noindent At the S-Comm transmitter [Fig.~\ref{fig:SCommSystem}(a-c)], three digitized data streams $S_{a}$, $S_{b}$, and $S_{c}$ are to be encoded and multiplexed in two optical modes. Towards this goal, six \textit{random and statistically independent} optical fields are prepared (assumed to be spectrally overlapping). The six fields are grouped into three bimodes identified by the labels $a$, $b$, and $c$, and each bimode is represented by a random vector:
\begin{equation}
|V_{\ell}\rangle=\begin{pmatrix}
E_{\ell1}\\E_{\ell2}\end{pmatrix},\quad\ell= a,b,c,
\end{equation}
where $E_{\ell1}$ and $E_{\ell2}$ denote the complex field amplitudes of the two modes underpinning the bimode, whose random intensities are $I_{\ell1}=|E_{\ell1}|^{2}$ and
$I_{\ell2}=|E_{\ell2}|^{2}$. At this point, to maintain generality, we do \textit{not} specify the nature of the random fluctuations (we do so in Section~\ref{sec:SCommNoise} below). We only assume that the fields are mutually uncorrelated, so that $\langle E_{j}E_{k}^{*}\rangle=0$ when $j\neq k$, where $\langle\cdot\rangle$ denotes an ensemble average. The mean intensity of any mode is $\langle I_{\ell j}\rangle=\langle|E_{\ell j}|^{2}\rangle$, where $\ell=a,b,c$ and $j=1,2$.

We start with the six uncorrelated modes having the same average intensity. Each bimode thus initially represents an incoherent bimodal field carrying no information, which is then utilized to encode one of the transmitted signals. To encode the data stream $S_{\ell}$ in the bimode $|V_{\ell}\rangle$, we direct the bimode to a coherence modulator [Fig.~\ref{fig:SCommSystem}, left] that modifies the two modes underpinning the bimode while satisfying two constraints \cite{Abouraddy26JOSAA1}:
\begin{enumerate}
\item The \textit{sum} of the mean intensities of the two modes maintains a constant value $S_{0}$:
\begin{equation}
\langle I_{\ell1}\rangle+\langle I_{\ell2}\rangle=S_{0},
\end{equation}
so that $S_{0}$ is the total bimode mean intensity.
\item The data stream $S_{\ell}$ is encoded in the \textit{difference} between the mean intensities of the two modes,
\begin{align} \label{eq1}
\left\langle I_{\ell1}\right\rangle-\left\langle I_{\ell2} \right\rangle = S_{\ell}.   
\end{align}
\end{enumerate}
These two constraints combine to yield mean modal intensities:
\begin{align}\label{eq2}
\langle I_{\ell1}\rangle=\tfrac{1}{2}(S_{0}+S_{\ell}),\quad  \langle I_{\ell2}\rangle=\tfrac{1}{2}(S_{0}-S_{\ell}),\quad  \ell=a,b,c.    
\end{align}
The total mean intensity of all three bimodes is $3S_{0}$. We assume here for concreteness that the signal $S_{\ell}$ takes on the values $\pm S_{0}$, in which case $\langle I_{\ell 1}\rangle=0$ or~$S_{0}$, and $\langle I_{\ell 2}\rangle=S_{0}$ or~$0$, respectively; other choices are discussed in Ref.~\cite{Abouraddy26JOSAA1} but are not pursued here. We refer to this stage of the S-Comm transmitter as \textit{coherence modulation} [Fig.~\ref{fig:SCommSystem}(a)].

Each bimode is subsequently subjected to a different unitary:
\begin{align}\label{eq:Unitaries}
\hat{U}_{a}=\tfrac{1}{\sqrt{2}}
\begin{pmatrix}1 & - 1 \\1 & 1\end{pmatrix},\, 
\hat{U}_{b}=\tfrac{1}{\sqrt{2}}
\begin{pmatrix}1 & i \\i & 1\end{pmatrix},\,  
\hat{U}_{c}=\begin{pmatrix}1 & 0 \\0 & 1\end{pmatrix},   
\end{align}
to produce three new random vectors $\hat{U}_{a}|V_{a} \rangle$, $\hat{U}_{b}|V_{b}\rangle $, and $\hat{U}_{c}| V_{c} \rangle$, without changing the total mean intensity of $3S_{0}$. This stage of the S-Comm transmitter is referred to as \textit{Stokes encoding} [Fig.~\ref{fig:SCommSystem}(b)]. We finally form an equal-weight superposition of the bimodes to generate a single bimodal field described by the vector:
\begin{align}\label{eq:ChannelFields}
|V\rangle &= \tfrac{1}{\sqrt{3}}\left(\hat{U}_{a}\left| V_{a}\rangle+\hat{U}_{b}\right|V_{b}\rangle+\hat{U}_{c}|V_{c}\rangle\right)\nonumber\\  
&=\tfrac{1}{\sqrt{6}}\begin{pmatrix}
E_{a1}-E_{a2}+E_{b1}+iE_{b2}+{\sqrt{2}E}_{c1} \\
E_{a1}+E_{a2}+iE_{b1}+E_{b2}+{\sqrt{2}E}_{c2}
\end{pmatrix}=\begin{pmatrix}E_{1}''\\E_{2}''\end{pmatrix},   
\end{align}
which is then transmitted over the two-mode optical channel. We refer to this stage of the S-Comm transmitter as \textit{Stokes multiplexing} [Fig.~\ref{fig:SCommSystem}(c)]. The normalization factor $\frac{1}{\sqrt{3}}$ guarantees that the transmitted bimode has a total mean intensity of $S_{0}$ (as the underlying modes are uncorrelated) and supports the transmission of \textit{three} data streams over two modes.

\subsection{Signals in the optical channel}

The modal intensities in the optical channel produced by the S-Comm transmitter are $I_{1}''=|E_{1}''|^{2}$ and $I_{2}''=|E_{2}''|^{2}$ [Fig.~\ref{fig:SCommSystem}(d)]. Because the six source fields $E_{\ell j}$ are statistically independent, the mean intensities $\langle I_{1}''\rangle$ and $\langle I_{2}''\rangle$ are simply the sums of the mean intensities of the constituent fields, so that:
\begin{align}
\langle I_{1}''\rangle=&\tfrac{1}{3}(S_{0}+\langle I_{c1}\rangle)=\tfrac{1}{2}(S_{0}+\tfrac{1}{3}S_{c}),\nonumber\\
\langle I_{2}''\rangle=&\tfrac{1}{3}(S_{0}+\langle I_{c2}\rangle)=\tfrac{1}{2}(S_{0}-\tfrac{1}{3}S_{c}),
\end{align}
with $\langle I_{1}''\rangle+\langle I_{2}''\rangle=S_{0}$. Note that the data stream $S_{c}$ can be readily observed by recording the mean intensity of either channel mode. In absence of the third data stream $S_{c}$, the mean modal intensities are both constant. Access to either mode in the optical channel reveals no information about the multiplexed data streams $S_{a}$ and $S_{b}$ when measuring the average intensity. This scheme therefore constitutes a new form of secure information transfer that we refer to as `secure S-Comm'. We thus refer to the third data stream $S_{c}$ as a `public' channel because it can be recovered by measuring the mean intensity in any of the channel modes \cite{Abouraddy26JOSAA1,Shiri26SCommExp}. The goal at the S-Comm receiver is to retrieve all three data streams from the two channel modes.

\subsection{S-Comm receiver}\label{receiver}

At the S-Comm receiver, three copies of the received bimodal field $|V\rangle$ are prepared, a process we refer to as \textit{Stokes demultiplexing} [Fig.~\ref{fig:SCommSystem}(e)]. Each copy of $|V\rangle$ is subjected to one of the inverse unitary
transformations $\hat{U}_{a}^{\dagger}$, $\hat{U}_{b}^{\dagger}$, or $\hat{U}_{c}^{\dagger}$, thereby yielding three new bimodes $|V_{\ell}'\rangle=\hat{U}_{\ell}^{\dagger}|V\rangle=\begin{pmatrix}E_{\ell1}'\\E_{\ell2}'\end{pmatrix}$. We refer to this stage as \textit{Stokes decoding} [Fig.~\ref{fig:SCommSystem}(f)]. The outcome of Stokes decoding is a set of six modes with amplitudes:
\begin{align} \label{eq7}
\begin{split}
E_{a1}' &= \tfrac{1}{\sqrt{3}}\left\lbrack E_{a1} + \tfrac{1+i}{2}(E_{b1}+E_{b2})+\tfrac{1}{\sqrt{2}}(E_{c1}+E_{c2}) \right\rbrack,\\
E_{a2}' &= \tfrac{1}{\sqrt{3}}\left\lbrack E_{a2} - \tfrac{1-i}{2}(E_{b1}-E_{b2})-\tfrac{1}{\sqrt{2}}(E_{c1}-E_{c2}) \right\rbrack,\\
E_{b1}' &= \tfrac{1}{\sqrt{3}}\left\lbrack E_{b1} + \tfrac{1-i}{2}E_{a1}-\tfrac{1+i}{2}E_{a2} +  \tfrac{1}{\sqrt{2}} ( E_{c1} - iE_{c2})\right\rbrack,\\ 
E_{b2}' &= \tfrac{1}{\sqrt{3}}\left\lbrack E_{b2}+\tfrac{1-i}{2}E_{a1}+\tfrac{1+i}{2}E_{a2}-\tfrac{1}{\sqrt{2}}(iE_{c1}-E_{c2})\right\rbrack,\\ 
E_{c1}' &=\tfrac{1}{\sqrt{3}}\left\lbrack {E}_{c1}+
\tfrac{1}{\sqrt{2}}\left( E_{a1}-E_{a2}+E_{b1}+iE_{b2}\right)\right\rbrack,\\
E_{c2}' &= \tfrac{1}{\sqrt{3}} \left\lbrack{E}_{c2}+
\tfrac{1}{\sqrt{2}} \left( E_{a1} + E_{a2} + iE_{b1} + E_{b2}\right)\right\rbrack.
\end{split}
\end{align}
We thus have a mapping from the six source fields $E_{\ell j}$ at the S-Comm transmitter input to six new fields $E_{\ell j}'$ at the S-Comm receiver output. Once again, because the source fields $E_{\ell j}$ are statistically independent, the mean intensity of each output field $E_{\ell j}'$ is the sum of the mean intensities of its constituent fields:
\begin{align}
\langle I_{aj}'\rangle=&\tfrac{1}{3}\langle I_{aj}\rangle+\tfrac{1}{6}\left\{\langle I_{b1}\rangle+\langle I_{b2}\rangle+\langle I_{c1}\rangle+\langle I_{c2}\rangle\right\},\nonumber\\
\langle I_{bj}'\rangle=&\tfrac{1}{3}\langle I_{bj}\rangle+\tfrac{1}{6}\left\{\langle I_{a1}\rangle+\langle I_{a2}\rangle+\langle I_{c1}\rangle+\langle I_{c2}\rangle\right\},\nonumber\\
\langle I_{cj}'\rangle=&\tfrac{1}{3}\langle I_{cj}\rangle+\tfrac{1}{6}\left\{\langle I_{a1}\rangle+\langle I_{a2}\rangle+\langle I_{b1}\rangle+\langle I_{b2}\rangle\right\},
\end{align}
so that $\langle I_{aj}'\rangle=\tfrac{1}{3}\{S_{0}+\langle I_{aj}\rangle\}$, $\langle I_{bj}'\rangle=\tfrac{1}{3}\{S_{0}+\langle I_{bj}\rangle\}$, and $\langle I_{cj}'\rangle=\tfrac{1}{3}\{S_{0}+\langle I_{cj}\rangle\}$, with $j=1,2$. While the modal sums are the same, $\langle I_{\ell1}'\rangle + \langle I_{\ell2}'\rangle=S_{0}$, $\ell=a,b,c$, the mean modal intensities are given by:
\begin{align} \label{eq11a}
\langle I_{\ell1}'\rangle=\tfrac{1}{2}\left(S_{0}+\tfrac{1}{3}S_\ell\right),\quad 
\langle I_{\ell2}'\rangle=\tfrac{1}{2}\left(S_{0}-\tfrac{1}{3}S_\ell\right).
\end{align}
Consequently, the difference between the mean intensities of each output bimode is proportional to that of the corresponding coherence-modulated bimode at the S-Comm transmitter,
\begin{align}
\langle\Delta_{\ell}\rangle=\langle I_{\ell1}'\rangle-\langle I_{\ell2}'\rangle=\tfrac{1}{3}\{\langle I_{\ell1}\rangle-\langle I_{\ell2}\rangle\}=\tfrac{1}{3}S_{\ell}.   
\end{align}
Therefore, differential detection of pairs of fields at the S-Comm receiver output yields signals that are proportional to the three encoded data streams. Retrieving the three multiplexed data streams thereby completes the S-Comm protocol. 

Although the two modal fields comprising each of the \textit{input} bimodes $|V_{\ell}\rangle$ at the S-Comm transmitter are uncorrelated, the fields comprising each of the \textit{output} bimodes at the S-Comm receiver are partially correlated, with correlations $G'_\ell= \langle E'_{\ell1} E'^*_{\ell2} \rangle$, as determined by the terms in Eq.~\ref{eq7}: 
\begin{align} \label{eq12a}
G'_a = -\tfrac{1}{6}(S_c+iS_b), \quad G'_b = \tfrac{1}{6}(S_a+iS_c), \quad G'_c = \tfrac{1}{6}(S_a-iS_b),
\end{align}
and therefore:
\begin{align} \label{eq12c}
\begin{split}
\left|G'_a\right|^2&= \tfrac{1}{36}(\left|S_b\right|^2+\left|S_c\right|^2), \\
\left|G'_b\right|^2&= \tfrac{1}{36}(\left|S_c\right|^2+\left|S_a\right|^2), \\
\left|G'_c\right|^2&= \tfrac{1}{36}(\left|S_a\right|^2+\left|S_b\right|^2). 
\end{split}
\end{align}

\begin{figure*}[t!]
\centering
\includegraphics[width=4.75in]{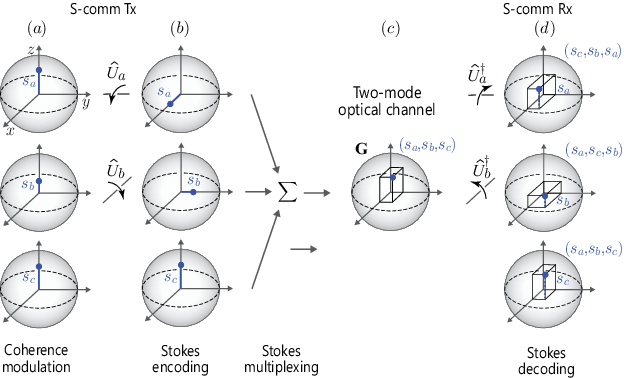}
\caption{Transformations of the Stokes vectors $\vec{s}_{a}$, $\vec{s}_{b}$, and $\vec{s}_{c}$ associated with three bimodes over the course of the S-Comm protocol, illustrated as actions on the Poincar\'e sphere (PS) in Stokes space. Initially, all three bimodes are incoherent (comprising a pair of equal-intensity, uncorrelated modes) and are furthermore mutually uncorrelated. They are thus represented at the origin $\vec{s}_{\ell}=(0,0,0)$, $\ell=a,b,c$. (a) Coherence modulation. After coherence modulation, the Stokes vectors are transported to the PS vertical axis, $\vec{s}_{\ell}=(0,0,S_{\ell})$, $\ell=a,b,c$. We assume here that $S_{\ell}=\pm S_{0}$. (b) Stokes encoding. Rotations on the PS are implemented in Stokes space by the $\hat{U}_\ell$ unitaries. The three Stokes vectors $\vec{s}_{\ell}$ now lie along orthogonal directions in Stokes space: $\vec{s}_{a}=(S_{a},0,0)$, $\vec{s}_{b}=(0,S_{b},0)$, and $\vec{s}_{c}=(0,0,S_{c})$; note that $\hat{U}_{c}$ is the identity operator. (c) Stokes multiplexing. Superposition of the three bimodes into a single bimode yields a new Stokes vector $\vec{s}=\tfrac{1}{3}\{\vec{s}_{a}+\vec{s}_{b}+\vec{s}_{c}\}$ transmitted to the S-Comm receiver. Although the Stokes vectors in (b) all lie on the PS surface, the Stokes vector associated with the bimodal field resulting from their superposition does \textit{not}; rather $\vec{s}=\tfrac{1}{3}(S_{a},S_{b},S_{c})$, with length $\tfrac{1}{3}\sqrt{S_{a}^{2}+S_{b}^{2}+S_{c}^{2}}$. This is the field transmitted over the optical channel. (d) Stokes decoding. Inverse rotations implemented by the unitaries $\hat{U}_{\ell}^{\dagger}$ at the S-Comm receiver produce the Stokes vectors $\vec{s}_{a}'=\tfrac{1}{3}(S_{c},S_{b},S_{a})$, $\vec{s}_{b}'=\tfrac{1}{3}(S_{a},S_{c},S_{b})$, and $\vec{s}_{c}'=\tfrac{1}{3}(S_{a},S_{b},S_{c})$. The data stream $S_{\ell}$ is brought onto the vertical axis via $\hat{U}_{\ell}^{\dagger}$, and can thus be recovered via differential detection.}
\label{fig:Poincare}
\end{figure*}


\subsection{Geometrical Interpretation} 

The foregoing construction admits a simple geometrical interpretation in terms of Stokes vectors comprising the Stokes parameters as Cartesian coordinates in a real 3D Stokes space, whereupon unitaries correspond to rotations on the Poincar{\'e} sphere (PS), as illustrated in Fig.~\ref{fig:Poincare}. Each initially incoherent bimode comprises two uncorrelated modes of equal mean intensity, and is thus represented by a Stokes vector $\vec{s}_{\ell}=(0,0,0)$ at the origin of Stokes space. After the data streams $S_{\ell}$ are introduced into the bimodes via coherence modulation, the random vectors $|V_{\ell}\rangle$ correspond to diagonal coherence matrices represented by Stokes vectors $\vec{s}_{\ell}=(0,0,S_{\ell})$, $\ell=a,b,c$ [Fig.~\ref{fig:Poincare}(a)]. The unitaries $\hat{U}_{a}$, $\hat{U}_{b}$, and $\hat{U}_{c}$ in Eq.~\ref{eq:Unitaries} rotate these vectors in Stokes space around the three Cartesian directions, producing Stokes vectors $\vec{s}_{a}=(S_{a},0,0)$,
$\vec{s}_{b}=\left( 0,S_{b},0 \right)$, and $\vec{s}_{c}=( 0,0,S_{c})$ associated with the Stokes-encoded bimodes [Fig.~\ref{fig:Poincare}(b)]. Because $S_{\ell}=\pm S_{0}$, the Stokes vector representing each data stream toggles between two points on diametrically opposing points on the PS (antipodes). These two points correspond to orthogonal states of the bimode \cite{Abouraddy27JOSAA3}. However, the fields associated with $\vec{s}_{a}$, $\vec{s}_{b}$, and $\vec{s}_{c}$ are \textit{not} orthogonal to each other. Rather, they are Hilbert-Schmidt (HS) orthogonal \cite{Falkoff51JOSA,Fano54PR,Fano57RMP,Schwinger60PNAS,Hioe81PRL,Miller19AOP,Siewert22JPC}, which corresponds to the geometric orthogonality of the Stokes vectors in Stokes space \cite{Abouraddy27JOSAA3}.

The equal-weight superposition of the three Stokes vectors (after Stokes multiplexing) is associated with the vector $\vec{s}=\tfrac{1}{3}\left(S_{a},S_{b},S_{c} \right)$ and corresponds to the coherence matrix:
\begin{align}\label{eq-CoherenceMatrix}
\mathbf{G}'=\frac{1}{6}\left(\begin{array}{cc}3S_0+S_{c}&S_{a}-iS_{b}\\S_{a}+iS_{b}&3S_0-S_{c}\end{array}\right)\;.
\end{align}
The resulting Stokes vector $\vec{s}$ can take on one of eight different values $\vec{s}=\tfrac{1}{3}(\pm S_{0},\pm S_{0},\pm S_{0})$, corresponding to the 8~vertices of the cube inside the PS depicted in Fig.~\ref{fig:Poincare}(c). We have thus multiplexed three independent data streams into two modes, which are transmitted over a two-mode optical channel \cite{Abouraddy26JOSAA1,Shiri26SCommExp}. 

At the S-Comm receiver, applying the inverse unitaries $\hat{U}_{a}^{\dagger}$, $\hat{U}_{b}^{\dagger}$, and ${U}_{c}^{\dagger}$ rotates the associated Cartesian component back onto the third (vertical) Stokes axis, associated with Stokes decoding [Fig.~\ref{fig:Poincare}(d)]. After each unitary, a pair of detectors record the modal intensities and their difference is obtained (differential detection), which identifies the vertical component of the Stokes vector. Therefore, each unitary coupled with differential detection recovers the quantities $\frac{1}{3}S_{a}$,$\frac{1}{3}S_{b}$, and $\frac{1}{3}S_{c}$ with identical sensitivity. The S-Comm receiver operation is therefore equivalent to a balanced tomographic measurement of the three components of the Stokes vector \cite{AzzamStokesReview,Rudnick2021RotatedStokes, Halder21OL,SimonPoincareSphere} . 

\section{Noise in S-Comm}\label{sec:SCommNoise}

\subsection{Transfer matrix formulation of S-Comm fields}

The S-Comm system uses six optical fields, which are labeled here $E_{j}$ for convenience ($j=1,\cdots,6$), generated by six independent and statistically identical sources with mean intensities $\langle I_{j}\rangle=\langle |E_{j}|^2\rangle$ modulated to encode the data streams as follows:
\begin{align} \label{IS}
\begin{split}
\langle I_{1}\rangle &=\tfrac{1}{2}(S_{0}+S_{a}), \quad
\langle I_{2}\rangle=\tfrac{1}{2}(S_{0}-S_{a}), \\
\langle I_{3}\rangle &=\tfrac{1}{2}(S_{0}+S_{b}), \quad
\langle I_{4}\rangle=\tfrac{1}{2}(S_{0}-S_{b}), \\
\langle I_{5}\rangle &=\tfrac{1}{2}(S_{0}+S_{c}), \quad 
\langle I_{6}\rangle=\tfrac{1}{2}(S_{0}-S_{c}).
\end{split}
\end{align}
The S-Comm transmitter is configured such that the two fields $E_{1}''$ and $E_{2}''$ transmitted over the channel are related to the six source fields $E_{j}$ by the linear transformation $E''_{k}=\sum_{j}h_{kj}E_{j}$, $k=1,2$, where $h_{kj}$ are elements of the $2\times6$ matrix $\mathsf{H}$ based on Eq.~\ref{eq:ChannelFields}:
\begin{align} \label{MatrixH}
\mathsf{H}=\tfrac{1}{\sqrt{6}}\begin{bmatrix}
1 & -1 & 1 & i & \sqrt{2} & 0 \\
1 & 1 & i & 1 & 0 & \sqrt{2}   
\end{bmatrix}.
\end{align}
The six output fields at the S-Comm receiver $E'_{j}$ are related to the six source fields by the linear transformation $E'_{r}=\sum_{j}p_{rj}E_{j}$, where $p_{rj}$ are elements of the $6\times6$ matrix based $\mathsf{P}$ on Eq.~\ref{eq7}:
\begin{align} \label{MatrixU}
\mathsf{P}=\tfrac{1}{\sqrt{3}}\begin{bmatrix}
1 & 0 & \alpha & \alpha & \beta  & \beta \\
0 & 1 & -\alpha^* & \alpha^* & -\beta & \beta  \\
\alpha^* & -\alpha & 1 & 0 & \beta & -i\beta \\
\alpha^* & \alpha & 0 & 1 & -i\beta & \beta \\
\beta & -\beta & \beta & i\beta & 1 & 0 \\
\beta & \beta & i\beta & \beta & 0 & 1
\end{bmatrix},
\end{align}
with $\alpha =\tfrac{1}{2}(1+i)$ and $\beta=\tfrac{1}{\sqrt{2}}$.

The detectors record the received intensities $I'_{j}=|E'_{j}|^{2}$ and determine the pair  
differences  $\Delta_{rs}=I'_{r}-I_{s}'$ labeled:  
\begin{equation}
\Delta_{a}=\Delta_{12}=I'_{1}-I'_{2}, \quad \Delta_{b}=\Delta_{34}=I'_{3}-I'_{4}, \quad
\Delta_{c} =\Delta_{56}=I'_{5}-I'_{6},  
\end{equation}
with mean values $\langle\Delta_{\ell}\rangle=\langle I_{r}'\rangle-\langle I_{s}'\rangle=\tfrac{1}{3}S_{\ell}$, $\ell=a,b,c$.

\subsection{Noise models for the source fields}

In this analysis, we examine the statistics of the intensities of the transmitted fields $I_{k}''$ ($k=1,2$), the detected field intensities $I_{j}'$ ($j=1,\cdots,6$), and the differential signals $\Delta_\ell$ ($\ell=a,b,c$), for the following three statistical models of the source fields:
\begin{enumerate}
\item Fields generated by thermal sources. We refer to this statistical model as `thermal-noise model', whose critical feature is that $\langle I_{j}^{2}\rangle=2\langle I_{j}\rangle^{2}$.
\item Fields with deterministic amplitudes but random phases uniformly distributed in the range $[0,2\pi]$. We refer to this statistical model as `random-phase model', whose critical feature is that $\langle I_{j}^{2}\rangle=\langle I_{j}\rangle^{2}$.
\item Fields generated by lasers with independent random phases and amplitudes, which we refer to as `laser model'. In this case we have $\langle I^{2}_{j}\rangle=(1+\kappa)\langle I_{j}\rangle^{2}$, where $\kappa$ is the relative intensity noise parameter: $\kappa=0$ gives the random-phase model and $\kappa=1$ gives the thermal model. One limitation of this model is the assumption that intensity and phase noise are independent. Real lasers can violate this assumption, since amplitude-phase coupling can exist in semiconductor lasers \cite{Henry82IEEEJQE}.
\end{enumerate}

\subsection{Statistics of the channel fields}

We start by analyzing the two fields $E_{1}''$ and $E_{2}''$ in the optical channel. The mean $I''_{k}=|E''_{k}|^{2}$ can be determined from the matrix $\mathsf{H}$ in Eq.~\ref{MatrixH}, and is given by $\langle I''_{k}\rangle=\sum_{j}|h_{kj}|^{2}\langle I_{j}\rangle$. The covariance of the two channel fields is given by:
\begin{equation}\label{Channel-Cov}
\mathrm{Cov}(I''_{k},I''_{m})=\sum_{j} |h_{kj}|^{2}|h_{mj}|^{2}\big(\langle I^{2}_{j}\rangle  -2\langle I_{j}\rangle^{2}\big)+\big|\sum_{j} h_{kj}h^{*}_{\ell j}\langle I_{j}\rangle\big|^{2},
\end{equation}
with the variance of each field given by $\mathrm{Var}(I''_{k})=\mathrm{Cov}(I''_{k},I''_{k})$ obtained by setting $k=m$ in the expression for the covariance.

Substituting from Eq.~\ref{IS}, we obtain the means $\langle I''_{1}\rangle=\tfrac{1}{2}(S_{0}+\tfrac{1}{3}S_{c})$ and $\langle I''_{2}\rangle=\tfrac{1}{2}(S_{0}-\tfrac{1}{3}S_{c})$, which are independent of $S_{a}$ and $S_{b}$. This result is independent of the statistical model for the field and relies solely on the fact that the initial fields are statistically independent. To determine the variances and covariance of the channel fields we need to find the mean-squared intensities $\langle I^2_j\rangle$, which depend on the statistical model of the source fields $E_{j}$.

\noindent\textbf{Thermal model}. Substituting $\langle I^{2}_{j}\rangle=2\langle I_{j}\rangle^{2}$, we obtain:
\begin{align}
\mathrm{Var}(I''_{1})&=\tfrac{1}{36}(3S_{0}+S_{c})^{2},\nonumber\\
\mathrm{Var}(I''_{2})&=\tfrac{1}{36}(3S_{0}-S_{c})^{2}, \nonumber\\
\mathrm{Cov}(I''_{1},I''_{2})&=\tfrac{1}{36}(S_{a}^{2}+S_{b}^{2}).
\end{align}
The variances are independent of $S_{a}$ and $S_{b}$, and the covariance is nonnegative and dependent on only $S_{a}^{2}+S_{b}^{2}$.

\noindent\textbf{Random-phase model}. Substituting $\langle I^2_j\rangle=\langle I_j\rangle^2$, we obtain:
\begin{align}
 \mathrm{Var}(I''_{1})&=\tfrac{1}{36}\big[ 7S_{0}^{2}+4S_{0}S_{c}-\tfrac{1}{2}(S_{a}^{2}+S_{b}^{2})\big],\nonumber \\
\mathrm{Var}(I''_{2})&=\tfrac{1}{36}\big[7S_{0}^{2}-4S_{0}S_{c}-\tfrac{1}{2}(S_{a}^{2}+S_{b}^{2})\big],\\
\mathrm{Cov}(I''_{1},I''_{2})&=\tfrac{1}{36}\big[\tfrac{1}{2}(S_{a}^{2}+S_{b}^{2})-S_{0}^{2}\big].
\end{align}
These variances are smaller than those in the thermal model because of lack of intensity noise, and the covariance may be negative if $|S_{a}|<S_{0}$ or $|S_{b}|<S_{0}$. Using $S_{a},S_{b}=\pm S_{0}$ yields $\mathrm{Cov}(I_{1}'',I_{2}'')=0$.

\noindent\textbf{Laser model}. Substituting $\langle I^{2}_{j}\rangle=(1+\kappa)\langle I_{j}\rangle^{2}$, we obtain:
\begin{align}
&\mathrm{Var}(I''_1)=\tfrac{1}{36}\big[(3S_0+S_c)^2-(1-\kappa)\big(S_0^2+S^2_{ab}+(S_0+S_c)^2\big)\big],\nonumber\\
&\mathrm{Var}(I''_2)=\tfrac{1}{36}\big[(3S_0-S_c)^2-(1-\kappa)\big(S_0^2+S^2_{ab}+(S_0-S_c)^2\big)\big],\nonumber\\
&\mathrm{Cov}(I''_1,I''_2)=\tfrac{1}{36}\big[S_a^2+S_b^2-(1-\kappa)\big(S_0^2+S^2_{ab}\big)\big],    
\end{align}
where $S^2_{ab}=\tfrac12(S_a^2+S_b^2)$.

\subsection{Statistics of the detected signals}

The means and variances of the six received intensities $I'_j$ are related to the mean and mean-squared values of the source intensities $I_j$ via the relations: 
\begin{align} \label{Rec-mean}
\langle I'_{r}\rangle&=\sum_{j}|p_{rj}|^{2}\langle I_{j}\rangle,\\ \label{Rec-Cov}
\mathrm{Cov}(I'_{r},I'_{s})&=\sum_{j} |p_{rj}|^{2}|p_{sj}|^{2}\big(\langle I^2_j\rangle  - 2\langle I_{j}\rangle^{2}\big) 
+\big|\sum_{j}p_{kj}p^{*}_{\ell j}\langle I_{j}\rangle\big|^{2},
\end{align}
where $p_{rj}$ are elements of the matrix $\mathsf{P}$ in Eq.~\ref{MatrixU}, and the variances are $\mathrm{Var}(I'_{r}) =\mathrm{Cov}(I'_{r},I'_{r}) $. The means of the intensity differentials $\Delta_{rs} = I_{r}'-I_{s}'= \sum_{j}(|p_{rj}|^{2}-|p_{sj}|^{2})I_{j}$ verify the relation $\langle\Delta_{\ell}\rangle=\tfrac{1}{3}S_{\ell}$, $\ell=a,b,c$. The variances depend on the statistical model of the original source fields.  

\noindent\textbf{Random-phase model}. Setting $\langle I_{j}^{2}\rangle=\langle I_{j}\rangle^{2}$ yields the variances:
\begin{align}\label{VarPhas0}
\begin{split}
\mathrm{Var}(\Delta_{a})=\frac{1}{18} \big(8S_0^2- S_b^2 -S_c^2\big),\\
\mathrm{Var}(\Delta_{b})=\frac{1}{18} \big(8S_0^2- S_a^2 -S_c^2\big),\\
\mathrm{Var}(\Delta_{c})=\frac{1}{18} \big(8S_0^2- S_a^2 -S_b^2\big).
\end{split}
\end{align}
The variance of each measured signal is therefore diminished by the other two signals. In other words, the signals share a common noise budget rather than acting as statistically independent information carriers. Since $S^{2}_{b}+S^{2}_{c}\le S^{2}_{0}$, the minimum and maximum values of the variance of $\Delta_{a}$ vary from $\tfrac{1}{3}S^{2}_{0}$ to $\tfrac{4}{9}S^{2}_{0}$. By symmetry, the same bounds apply to $\Delta_{b}$ and $\Delta_{c}$.  
Equations~\ref{VarPhas0} may be expressed in the compact form:
\begin{align}\label{VarPhas1-0}
\mathrm{Var}(\Delta_{\ell})=\frac{1}{18} \big[(8-P^2)S_0^2+ S_\ell^2 \big] ,\quad \ell=a,b,c,
\end{align}
where $P^{2}=(S^{2}_{a}+S^{2}_{b}+S^{2}_{c})/S^{2}_{0}$.

\noindent\textbf{Thermal model}. Setting $\langle I^{2}_{j}\rangle=2\langle I_{j}\rangle^{2}$ yields:
\begin{align} \label{VarTherm0}
\begin{split}
\mathrm{Var}(\Delta_a)=\frac{1}{18}\big[9S_0^2 
+  S_a^2-S_b^2-S_c^2 \big],\\
\mathrm{Var}(\Delta_b)=\frac{1}{18}\big[9S_0^2 
+  S_b^2-S_a^2-S_c^2 \big],\\
\mathrm{Var}(\Delta_c)=\frac{1}{18}\big[9S_0^2 
+  S_c^2-S_a^2-S_b^2  \big],
\end{split}
\end{align}
or simply:
\begin{align} \label{VarTherm2-0}
\mathrm{Var}(\Delta_{\ell})=\frac{1}{18} \big[(9-P^{2})S_{0}^{2}+ 2S_\ell^{2} \big], \quad \ell=a,b,c.
\end{align}
These variances are greater than those for the random-phase model by the factor $\frac{1}{18} (S_{0}^{2}+S_{\ell}^{2})$. This difference is exactly the contribution of intensity noise in thermal light. For $S_{a}=0$ and $S_{b}=S_{c}=\pm S_{0}$, $\mathrm{Var}(\Delta_{a})$ acquires its minimum value of $\tfrac{4}{9}S_{0}^{2}$. For $S_{a}=S_{0}$ and $S_{b}=S_{c}=0$, $\mathrm{Var}(\Delta_{a})$ acquires its maximum value of $\tfrac{5}{9}S_{0}^{2}$. Typically we have $S_{\ell}=\pm S_{0}$, so that $\mathrm{Var}(\Delta_{\ell})=\tfrac{4}{9}S_{0}^{2}$.

Since for thermal light the variance of the intensity equals the square of the mean, $\langle I^{2}\rangle-\langle I\rangle^{2}=\langle I\rangle^{2}$, the quantity 
\begin{align}
\mathrm{Var}(\Delta_{\ell})-\langle \Delta_{\ell} \rangle^{2}
=\frac{1}{18}(9-P^{2})S_{0}^{2}
\end{align}
represents excess noise. The excess noises of 
 the three reconstructed signals are therefore
all equal depending only on the optical intensity per bimode $S_0$ and the parameter $P$. Although the mean values of the three channels may be different and independently encode the transmitted data streams, they nevertheless share a common excess-noise value.

\noindent\textbf{Laser model}. Here $\langle I^{2}_{j} \rangle=(1+\kappa)\langle I_{j}\rangle^{2}$, and hence:
\begin{align} \label{VarLaser2}
\mathrm{Var}(\Delta_{\ell})=\frac{1}{18} \big[(8-P^{2})S_{0}^{2}+S_{\ell}^{2}\big]+\frac{\kappa}{18} (S^{2}_{0}+S^{2}_{\ell}),\quad \ell=a,b,c.
\end{align}
This expression reproduces Eq.~\ref{VarPhas1-0} for $\kappa=0$ and Eq.~\ref{VarTherm2-0} for $\kappa=1$.

\section{Additive noise in S-Comm}

\subsection{Stokes analysis of additive noise}

The two optical fields $E_{1}''$ and $E_{2}''$ arrive at the S-Comm receiver. We consider the presence of \textit{additive noise} in the two modes that we denote $n_{1}$ and $n_{2}$ added to the signal in the optical channel. First, we consider here noise fields $n_{1}$ and $n_{2}$ added to the optical fields $E_{1}''$ and $E_{2}''$ at the S-Comm receiver, and we determine the statistics of the signals at the outputs of the differential detectors. It is straightforward to show that the differential detector outputs are given by:
\begin{align}
\Delta_{a}=&2\mathrm{Re}\{n_{1}n_{2}^{*}\},\nonumber\\
\Delta_{b}=&- 2\mathrm{Im}\{n_{1}n_{2}^{*}\},\nonumber\\  
\Delta_{c}=&|n_{1}|^{2}-|n_{2}|^{2}.    
\end{align}
In essence, this is a study of the statistics of the Stokes parameters of the noise fields \cite{Barakat87,Wang-Takeda26}. If the complex noise variables $n_{1}$ and $n_{2}$ are statistically independent, $\langle n_{1}n_{2}^{*}\rangle=0$, and identically distributed with $\langle|n_{1}|^{2}\rangle=\langle|n_{2}|^{2}\rangle$, then the mean values of the differential detector outputs are $\Delta_{\ell}=0$, $\ell = a,b,c$.

We next determine the variances of the three noise signals:
\begin{align}
{\textrm{Var}}(\Delta_{a})&={\textrm{Var}}(n_{1}n_{2}^{*}+n_{1}^{*}n_{2}),\nonumber\\
{\textrm{Var}}(\Delta_{b})&={\textrm{Var}}(i\{n_{1}n_{2}^{*}- n_{1}^{*}n_{2}\}),\nonumber\\  
{\textrm{Var}}(\Delta_{c})&={\textrm{Var}}(|n_{1}|^{2}-| n_{2}|^{2}).
\end{align}
To evaluate these variances, we assume that the complex random variables \(n_{1}\) and \(n_{2}\) have
circular symmetry, i.e., their phases are uniformly distributed, then
\(\left\langle n_{j}^{2} \right\rangle = 0\ \)and therefore:
\begin{equation}
\begin{split}
{\textrm{Var}}(\Delta_{a})=&{\textrm{Var}}(\Delta_{b})=\  2\langle|n_{1}|^{2}\rangle\langle|n_{2}|^{2}\rangle=2\langle|n|^{2}\rangle^{2}, \\
{\textrm{Var}}(\Delta_{c})=&\langle|n_{1}|^{4}\rangle + \langle|n_{2}|^{4}\rangle-2\langle|n_{1}|^{2}\rangle\langle|n_{2}|^{2}\rangle\\
=&2\langle|n|^{4}\rangle-2\langle |n|^{2}\rangle^{2}=2\mathrm{Var}(|n|^{2})
\end{split}
\end{equation}
where the statistically independent $n_{1}$ and $n_{2}$ are taken to be samples of a random variable. Finally, if $n$ is a circular Gaussian random variable with mean power $\langle|n|^{2}\rangle$, then $\langle|n|^{4}\rangle =2\langle|n|^{2}\rangle^{2}$. Thus, all three random variables $\Delta_{\ell}$ have the same variance:
\begin{equation}
{\textrm{Var}}\left( \Delta_{\ell} \right) = 2\langle|n|^{2}\rangle^{2}, \quad \ell=a,b,c,   
\end{equation}
which is to be expected based on the spherical symmetry of the representation in Stokes space.

\subsection{Signal-to-noise ratio}

The signal-to-noise ratio (SNR) of the S-Comm system is:
\begin{equation}
\mathrm{SNR}_\mathrm{S}=\frac{\left(\frac{1}{3}S_{\ell}\right)^{2}}{2\langle |n|^{2}\rangle^{2}}.
\end{equation}
This is to be compared with a two-mode conventional intensity-modulation communication system
with power $S_{0}/2$ per mode in the
presence of additive noise $n$ per mode; i.e., with the same transmitted power of $S_{0}$, with intensity variance $\langle|n|^{2}\rangle^{2}$, which has  
a signal-to-noise ratio:
\begin{equation}
\mathrm{SNR}_\mathrm{C}=\frac{\left(\tfrac{1}{3} S_{0}\right)^{2}}{\langle|n|^{2}\rangle^{2}}.
\end{equation}
Therefore, the ratio between SNR for S-Comm and conventional communications is:
\begin{equation}
\frac{\mathrm{SNR_{S}}}{\mathrm{SNR}_{C}}=\frac{1}{2}.  
\end{equation}
Under these conditions, S-Comm provides the same SNR as the conventional system by
using optical power that is greater by a factor of $\sqrt{2}\approx1.41$.

\section{Impact of temporal averaging}

In any practical setting, the S-Comm receiver detectors do not sample the receiver-processed intensities $I'_{j}(t)=|E'_{j}(t)|^2$ instantaneously, but rather integrate the intensity over an interval of duration $T$ equal to the bit time, which generate six signals:  
\begin{align}
J_{j}=\frac{1}{T}\int_{0}^{T}I'_{j}(t)dt.   
\end{align}
The differences of pairs of these signals $\Delta_{rs}=J_r-J_s$ are calculated and the three variables 
$\Delta_{a}=\Delta_{12}=J_{1}-J_{2}$, $\Delta_{b}=\Delta_{34}=J_{3}-J_{4}$, and $\Delta_{c} =\Delta_{56}=J_{5}-J_{6}$ are the final outcomes. 

In this section, we derive expressions for the statistical properties of the time-averaged quantities $J_{j}$ and $\Delta_{\ell}$. These statistics depend on the temporal coherence functions of the source fields, 
\begin{align}
\langle E_i(t_1)E^*_j(t_2) \rangle = \langle I_i\rangle \delta_{ij}g(t_1-t_2),
\end{align}
where $g(t)$ is a normalized coherence function with coherence time $\tau_{c}=\int |g(t)|^{2} dt$ and $g(0)=1$. It follows that the coherence function of the processed fields at the S-Comm receiver is:
\begin{align}
G^{(1)}_{rs}(t_{1},t_{2})&=\langle E'_{r}(t_{1})E'^{*}_{s}(t_{2})\rangle=A_{rs}\,g(t_{1}-t_{2}),
\end{align}
where $A_{rs}=\sum_{j}p_{rj}p_{sj}^{*}\,\langle I_{j}\rangle$, and thus the mean of $J_{r}$ is $\langle I'_{r}\rangle=A_{rr}$. Consequently, the mean values $\langle \Delta_\ell\rangle$ are equal to $\frac13 S_\ell, \ell=a,b,c$. 
 
\begin{figure}[t!]
\centering
\includegraphics[width=7cm]{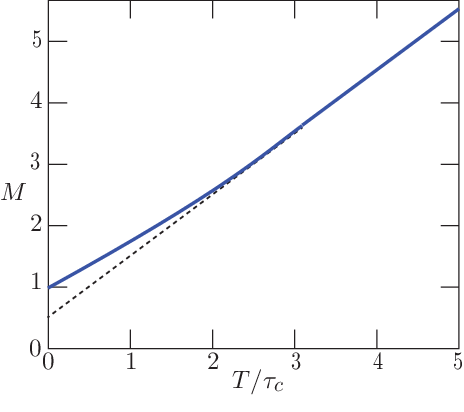}
\caption{Dependence of $M$ on $T/\tau_{\mathrm{c}}$ for the exponential coherence function. When $T\ll\tau_{\mathrm{s}}$ the bit duration is smaller than the source coherence time, we have $M\approx1$. When the detector averages over multiple coherence times per bit $T\gg\tau_{\mathrm{c}}$, then $M\approx t/\tau_{\mathrm{c}}$.}
\label{Fig:M}
\end{figure}

The variances and covariances of $J_{r}$ and $\Delta_\ell$ depend on the statistical model of the source fields $E_{j}$. However, one key parameter $M$ that appears in all models is defined by the relation:
\begin{align} \label{Mg}
\frac1M = \frac{1}{T^2}\iint_0^T |g(t_1-t_2)|^2\,dt_1dt_2.
\end{align}
This parameter represents the effective number of temporal modes within the duration $T$. For $T\ll\tau_{\mathrm{c}}$, $M\approx 1$, and for $T\gg \tau_{\mathrm{c}}$, $M\approx T/\tau_{\mathrm{c}}$. This can be seen by taking the specific example of an exponential coherence function $g(t)=e^{-|t|/\tau_{\mathrm{c}}}$, $\tfrac{1}{M}=\tfrac{1}{2\eta^{2}}[2\eta-1+e^{-2\eta}]$, where $\eta=T/\tau_{\mathrm{c}}$, and the dependence of $M$ on $T/\tau_c$ is illustrated in Fig.~\ref{Fig:M} in this case exemplifying the expected behavior. 
 
\subsection{Random-phase model}
In this model, the optical fields $E_j(t)=\sqrt{I_j}e^{i\varphi_j(t)}$ are generated by independent sources with deterministic intensities $I_j=|E_j|^2$, and statistically independent random phases $\varphi_j(t)$ with uniform distribution in the range $[0,2\pi]$. The fourth-order moment of the field is: 
\begin{align} \label{Phase-Moments}
\langle E_i(t_1)E_j^*(t_2)E_k(t_3)&E_m^*(t_4)\rangle 
=  I_iI_k\Big[\delta_{ij}\delta_{km}\,g_{12}g_{34}
+\delta_{im}\delta_{kj}\,g_{14}g_{32} \nonumber
\\ & -\delta_{ij}\delta_{km}\delta_{ik}\,\big(g_{12}g_{34}+g_{14}g_{32}-1\big)\Big],
\end{align}
where $g_{ij}\equiv g(t_i-t_j)$. The last term removes the double counting when $i=j=k=m$. This formula, together with the relation $E'_{r}(t)=\sum_{j} p_{kj}E_{j}(t)$ is used to determine moments of $I'_{r}(t)$, $J_{r}$, and $\Delta_{rs}$.

The intensity correlations $G^{(2)}_{rs}(t_1,t_2)=\langle I'_r(t_1)I'_s(t_2)\rangle$ are 
\begin{align}
G^{(2)}_{rs}(t_1,t_2)
=A_{rr}A_{ss}+\big(|A_{rs}|^2-B_{rs}\big)\,|g(t_1-t_2)|^2,
\end{align}
where:
\begin{align} \label{AB}
A_{rs}=\sum_{j} p_{rj}p_{sj}^{*}\,I_{j}, 
\qquad
B_{rs}=\sum_{j} |p_{rj}|^2|p_{sj}|^{2}\,I_{j}^{2}.
\end{align}
The variance and covariance of $J_{r}$ are:
\begin{align}
\mathrm{Var}(J_r)=\frac1M (A_{rr}^2-B_{rr}),\quad 
\mathrm{Cov}(J_r,J_s)=\frac1M (|A_{rs}|^2-B_{rs}),
\end{align}
where $M$ is defined in Eq.~\ref{Mg}. The variances of the detected intensity differences $\Delta_{rs}=J_r-J_s$ are: 
\begin{align} \label{VarPhas1}
\mathrm{Var}(\Delta_{rs})&=\frac1M\Big[A_{rr}^2+A_{ss}^2
-2|A_{rs}|^2-(B_{rr}+B_{ss}-2B_{rs})\Big] \nonumber\\
&= \frac1M \sum_{i\ne j}|p_{ri}^*p_{rj}-p_{si}^{*}p_{sj}|^{2}\,I_{i}I_{j}. 
\end{align}
These variances scale as $1/M$.

Finally, we use the relations between the original intensities and the Stokes parameters in Eq.~\ref{IS} together with Eqs.~\ref{AB} and the matrix elements in Eq.~\ref{MatrixU} to obtain:
\begin{align}\label{VarPhas2}
\;\mathrm{Var}(\Delta_{\ell})=\frac{1}{18M} \big[(8-P^{2})S_{0}^{2}+S_{\ell}^{2}\big]\;,\quad \ell=a,b,c,
\end{align}
where $P^{2}=(S^{2}_{a}+S^{2}_{b}+S^{2}_{c})/S^{2}_{0}$. This expression is identical to Eq.~\ref{VarPhas1-0} except for the scaling factor~$M$. In other words, time-averaging of the received signals reduces the variance but does not change the means, thereby increasing the signal-to-noise ration.

\subsection{Thermal-noise model}

Thermal optical fields $E_{j}(t)$ obey circular Gaussian statistics, for which
the Gaussian moment theorem applies []: 
\begin{align}
\langle E_i(t_1)E_j^*(t_2)E_k(t_3)E_m^*(t_4)\rangle
= I_{i}I_{k}\Big[\delta_{ij}\delta_{km}\,g_{12}g_{34}+\delta_{im}\delta_{kj}\,g_{14}g_{32}\Big],
\end{align}
where $g_{ij}=g(t_i-t_j)$. In comparison with Eq.~\ref{Phase-Moments} for the phase-noise model, there is no all-equal correction.  The case $i=j=k=m$ is now the correct sum of both pairings, and for $t_1=t_4$ and  $t_2=t_3$ this leads to the intensity correlation 
$\langle I_j(t_1)I_j(t_2) \rangle= \langle I_j\rangle^2 (1+|g(t_1-t_2)|^2$), known as the Siegert relation [].

Since linear combinations of \textit{statistically independent} Gaussian fields are Gaussian, the transformed fields $E'_j(t)$ have the intensity correlations:
\begin{align}
G^{(2)}_{rs}(t_1,t_2)&=\langle I'_r(t_1)I'_s(t_2)\rangle=A_{rr}A_{ss}+|A_{rs}|^2\,|g(t_1-t_2)|^2,
\end{align}
where $A_{rs}$ is defined in Eq.~\ref{AB}, while the $B_{rs}$ terms that appear in the phase-noise model are absent. Moments of the integrated intensities are given by:
\begin{align}
\mathrm{Var}(J_{r})=\frac{1}{M} A_{rr}^{2},\quad 
\mathrm{Cov}(J_{r},J_{s})=\frac{1}{M}|A_{rs}|^{2},
\end{align}
and variances of integrated-intensity differences
are: 
\begin{align} \label{VarTherm1}
\mathrm{Var}(\Delta_{rs})&=\frac{1}{M}\Big[A_{rr}^{2}+A_{ss}^{2}-2|A_{rs}|^{2}\Big]\nonumber \\
&= \frac1M \sum_{i j}|u_{ri}^*u_{rj}-u_{si}^*u_{sj}|^2\,I_iI_j.
\end{align}
Comparing Eq.~\ref{VarTherm1} for the thermal-noise model to Eq.~\ref{VarPhas1} for the phase-noise model, we see that the double summation in the latter excludes the $j=k$ diagonal terms. 
The noise still scales as $1/M$.

Using the $A_{rs}$ coefficients from Eq.~\ref{AB}, we obtain: 
\begin{align}\label{VarTherm2}
\mathrm{Var}(\Delta_{\ell})=\frac{1}{18M}\big[(9-P^{2})S_{0}^{2}+ 2S_{\ell}^{2}\big]\;\quad\ell=a,b,c,
\end{align}
which is identical to Eq.~\ref{VarTherm2-0} scaled by the factor $M$. These variances are greater than those for the phase-noise model by the factor $\frac{1}{18} (S_0^2+S_\ell^2 )/M$. This difference is exactly the contribution of the term $(B_{rr}+B_{ss}-2B_{rs})/M$ in Eq.~\ref{VarPhas1} that was previously subtracted, which came from the absence of intensity noise. 

\subsection {Laser model}
We consider now the laser model, assuming an intensity correlation:
\begin{align}
\langle I_j(t_1)\, I_j(t_2)\rangle= \langle I_j \rangle^{2} [1+ \kappa\,h(t_1-t_2)],
\end{align}
where $h(t)$ is a function of width $\tau_h=\int h(t)dt$, with $h(0)=1$, representing intensity fluctuations , and $\kappa$ is the relative intensity noise parameter []. Note that $\kappa=0$ yields the phase-noise model, which has deterministic intensity, while $\kappa=1$ and $h=|g|^2$ yields the thermal-field model. Realistic lasers lie in between. For a laser with $m$ modes we have $\kappa=1/m$. 

In this case, the fourth-order moment is 
\begin{align}
\langle E_iE_j^*(t_1)\,E_kE_m^*(t_2)\rangle
&=\delta_{ij}\delta_{km}\Big[\bar I_i\bar I_k+\delta_{ik}\,\kappa\bar I_i^{\,2}\,h\Big] \nonumber \\
&+\delta_{im}\delta_{jk}(1-\delta_{ij})\,\bar I_i\bar I_j\,|g|^2 .
\end{align}
Here, the all-equal case $i=j=k=m$ is not double counted; it involves only the intensity correlation because the phases cancel identically, so it carries the $\kappa h$ term and no $|g|^2$ term. The intensity correlations $G^{(2)}_{rs}(t_1,t_2)=\langle I'_r(t_1)I'_s(t_2)\rangle$ are 
\begin{align}
    G^{(2)}_{rs}(t_1,t_2)
&=A_{rr}A_{ss}+\big(|A_{rs}|^2-B_{rs}\big)|g(t_1-t_2)|^2 \nonumber \\
&+\kappa B_{rs}\,h(t_1-t_2).
\end{align}

To determine the statistics of the integrated intensities, we define another modal number, $M_{\mathrm{h}}$,  
\begin{align}
\frac{1}{M_{\mathrm{h}}}=\frac{1}{T^{2}}\iint_{0}^{T} h(t_{1}-t_{2})\,dt_{1}dt_{2}. 
\end{align}
This represents the intensity-fluctuation temporal modes. Then,
\begin{align}
\mathrm{Cov}(J'_{r},J'_{s})=\frac1M (|A_{rs}|^{2}-B_{rs})+\frac{\kappa}{M_{\mathrm{h}}}B_{rs}.
\end{align}
As an example, for exponential $h(t)=e^{-|t|/\tau_{\mathrm{h}}}$, we have $M_{\mathrm{h}}\approx T/2\tau_{\mathrm{h}}$ for $T\gg\tau_{\mathrm{h}}$ and $M_{\mathrm{h}}\to 1$ for $T\ll\tau_{\mathrm{h}}$.

The variances of the integrated-intensity differences are: 
\begin{align} \label{VarLaser1}
\mathrm{Var}(\Delta_{rs})=\frac{1}{M}\sum_{j\neq k}\langle I_{j}\rangle\langle I_{k}\rangle\,\big|p_{rj}p_{rk}^{*}-p_{sj}p_{sk}^{*}\big|^{2} \nonumber \\
+\frac{\kappa}{M_{\mathrm{h}}}\sum_{j}\langle I_{j}\rangle^{2}\big(|p_{rj}|^{2}-|p_{sj}|^{2}\big)^{2}. 
\end{align}
The first term is the phase-noise model with $M$ temporal modes. The second term is the diagonal $j=k$ part, now weighted by $\kappa$ and averaged over $M_h$ laser modes.  Setting $\kappa=1$ and $h=|g|^2$ (so $M_h=M$) recovers the thermal double sum, and setting $\kappa=0$ recovers the deterministic-intensity result.

Using the values of elements of the matrix $\mathsf{P}$ in Eq.~\ref{MatrixU} and substituting the expressions of the intensities $\langle I_{j}\rangle$ in terms of Stokes parameters (Eq.~\ref{IS}), we obtain: 
\begin{align} \label{VarLaser2}
\mathrm{Var}(\Delta_{\ell})=\frac{1}{18M} \big[S_0^2(8-P^2)+ S_\ell^2 \big] + \frac{\kappa}{18M_h} (S^2_0+S^2_\ell).
\end{align}
If the intensity fluctuations are slow compared with the detection time $T$ ($\tau_{\mathrm{h}}\gg T$), but phase fluctuations are fast compared with $T$ ($\tau_{\mathrm{c}}\ll T$), then $M_{\mathrm{h}}\to1$, while $M=T/\tau_{\mathrm{c}}$ is large, and  the second term dominates.   

\subsection{Signal-to-noise ratio}

The signal-to-noise ratio of the detected differential signals is:
\begin{equation}
\mathrm{SNR}=\frac{\langle\Delta_{\ell}\rangle^{2}}{{\mathrm{Var}(\Delta_{\ell})}}.
\end{equation}
Using the results developed above for the three models of the optical source fields, we can derive simple expressions for the SNR. We take $S_{\ell}=\pm S_{0}$ here, although this choice may not always be optimal.

For the phase-noise model we have $\mathrm{Var}(\Delta_{\ell})=\tfrac{1}{3M}S_{0}^{2}$, so that $\mathrm{SNR}=M/3$. For the thermal-noise model we have $\mathrm{Var}(\Delta_{\ell})=\tfrac{4}{9M}S_{0}^{2}$, so that $\mathrm{SNR}=M/4$. Finally, for the laser model we have $\mathrm{Var}(\Delta_{\ell})=\tfrac{1}{3M}S_{0}^{2}+\tfrac{\kappa}{9M_{\mathrm{h}}}S_{0}^{2}$, so that $\mathrm{SNR}=M/(3+\kappa M')$, where $M'=M/M_{\mathrm{h}}$. From this we can conclude that the phase-noise model provides the best SNR, and that the SNR can be improved by increasing $M$. This can be achieved by reducing the coherence time of the source or increasing the bit duration.

\section{Discussion and conclusion}

Stokes communication (S-Comm) can be viewed as a coherence-division multiplexing system in which the Stokes parameters of the coherence matrix associated with structured coherence are modulated by independent data streams. Because the number of Stokes parameters exceeds the number of modes themselves, this approach can transmit a larger number of independent data streams over an optical channel supporting a fixed number of modes than can be done in conventional communications schemes when relying solely on on-off keying (intensity modulation). Multiplexing and demultiplexing are implemented using unitary transformations and their inverses, respectively, applied to the coherence matrices at the S-Comm transmitter and receiver. These transformations are designed such that the measured differential intensity of each pair of modes is proportional to only a single Stokes parameter. Although the elements of the coherence matrix are ensemble averages of products of optical fields, the corresponding differential intensities are measured as time averages over each bit duration. Consequently, the field fluctuations are not completely averaged out, which may produce measurement errors and cross-talk between the estimated Stokes parameters.

A key factor governing the reduction of errors caused by chaotic fluctuations in the optical fields is the ratio of the bit duration to the coherence time of the optical source. Achieving a large ratio without increasing the bit duration--and hence without reducing the data rate—requires optical sources with short coherence times. The resulting trade-off between signal-to-noise ratio and data rate must therefore be carefully considered in the design of the system. Even when thermal fluctuations are sufficiently averaged out, however, shot noise ultimately becomes the dominant noise source and imposes a fundamental limit on system performance.

In our analysis of bimodal S-Comm, we have assumed that three data streams are encoded in the Stokes parameters ($S_{a}$, $S_{b}$, and $S_{c}$) associated with two-mode structured coherence. However, a different approach encodes 4~data streams in the two modes: two data streams are encoded in the Stokes parameters associated with the off-diagonal element of the coherence matrix ($S_{a}$ and $S_{b}$), and the remaining two data streams are encoded in the intensity of the two modes themselves via conventional modulation \cite{Abouraddy26JOSAA2}. A separate analysis of the noise associated with this system is needed. Future work will be directed to obtaining the probability density function of the detected differential intensity at the S-Comm receiver output, which can then be used to calculate the bit-error rate of S-Comm. It will also be important to extend the results presented here to the multimode S-Comm scenario \cite{Abouraddy26JOSAA2}.

In conclusion, we have analyzed the noise characteristics of a novel optical communication scheme: bimodal S-Comm in which three independent data streams are encoded in the Stokes parameters of two-mode structured coherence. By comparing three distinct models of the fluctuations intrinsic to the optical field, we have found that the phase-noise model has the smallest variance in the differential detected signal at the S-Comm receiver output. Moreover, time-averaging over the course of a bit (by reducing the data rate or reducing the source coherence time) increases the signal-to-noise ratio. These results lay the foundation for comparing the performance of S-Comm to conventional optical communication schemes.

\textbf{Acknowledgments.} This work was funded by the U.S. Office of Naval Research (ONR) under contract N00014-20-1-2789.

\bibliography{diffraction}

@BOOK{Saleh78,
  AUTHOR =       {B. E. A. Saleh},
  TITLE =        {Photoelectron Statistics},
  PUBLISHER =    {Springer},
  YEAR =         {1978},
  address =      {Berlin},
}

@ARTICLE{Okoro17Optica,
  AUTHOR =       {C. Okoro and H. E. Kondakci and A. F. Abouraddy and K. C. Toussaint},
  TITLE =        {Demonstration of an optical-coherence converter},
  JOURNAL =      {Optica},
  YEAR =         {2017},
  volume =       {4},
  pages =        {1052-1058},
}

@BOOK{Wolf07Book,
  AUTHOR =       {E. Wolf},
  TITLE =        {Introduction to the Theory of Coherence and Polarization of Light},
  PUBLISHER =    {Cambridge Univ. Press},
  YEAR =         {2007},
  address =      {Cambridge}
}

@ARTICLE{Abouraddy17OE,
  AUTHOR =       {A. F. Abouraddy},
  TITLE =        {What is the maximum attainable visibility by a partially coherent electromagnetic field in {Y}oung's double-slit interference?},
  JOURNAL =      {Opt. Express},
  YEAR =         {2017},
  volume =       {25},
  pages =        {18320-18331},
}

@ARTICLE{Harling24PRA,
  title = {Locked entropy in partially coherent optical fields},
  author = {M. Harling and V. A. Kelkar and K. C. Toussaint and A. F. Abouraddy},
  journal = {Phys. Rev. A},
  volume = {109},
  pages = {L021501},
  year = {2024},
}

@article{Harling24PRA2,
  title = {Isoentropic partially coherent optical fields that cannot be interconverted unitarily},
  author = {M. Harling and V. A. Kelkar and K. C. Toussaint and A. F. Abouraddy},
  journal = {Phys. Rev. A},
  volume = {110},
  issue = {1},
  pages = {013505},
  numpages = {11},
  year = {2024},
  month = {Jul},
  publisher = {American Physical Society},
}

@ARTICLE{Halder21OL,
  AUTHOR =       {A. Halder and A. Norrman and A. T. Friberg},
  TITLE =        {Poincar{\'e} sphere representation of scalar two-beam interference under spatial unitary transformations},
  JOURNAL =      {Opt. Lett.},
  YEAR =         {2021},
  volume =       {46},
  pages =        {5619-5622},
}

@ARTICLE{Gori06OL,
  AUTHOR =       {F. Gori and M. Santarsiero and R. Borghi},
  TITLE =        {Vector mode analysis of a {Y}oung interferometer},
  JOURNAL =      {Opt. Lett.},
  YEAR =         {2006},
  volume =       {31},
  pages =        {858-860},
}

@article{roques2024Light,
  title={Measuring, processing, and generating partially coherent light with self-configuring optics},
  author={C. Roques-Carmes and S. Fan and D. Miller},
  journal={Light Sci. Appl.},
  year={2024},
  volume =       {13},
  pages =        {260},
}

@ARTICLE{Bogaerts20Nature,
  AUTHOR =       {W. Bogaerts and D. P{\'e}rez and J. Capmany and D. A. B. Miller and J. Poon and D. Englund and F. Morichetti and A. Melloni},
  TITLE =        {Programmable photonic circuits},
  JOURNAL =      {Nature},
  YEAR =         {2020},
  volume =       {586},
  pages =        {207–216},
}

@ARTICLE{Miller19AOP,
  AUTHOR =       {D. A. B. Miller},
  TITLE =        {Waves, modes, communications, and optics: a tutorial},
  JOURNAL =      {Adv. Opt. Photon.},
  YEAR =         {2019},
  volume =       {11},
  pages =        {679-825},
}

@article{Harling22OE,
  title={Reversible inter-degree-of-freedom optical-coherence conversion via entropy swapping},
  author={M. Harling and V. Kelkar and C. Okoro and M. Diouf and A. F. Abouraddy and K. C. Toussaint},
  journal={Opt. Express},
  volume={30},
  pages={29584-29597},
  year={2022},
}

@ARTICLE{Harling23JO,
  AUTHOR =       {M. Harling and V. Kelkar and A. F. Abouraddy and K. C. Toussaint},
  TITLE =        {Reversible coherence conversion across optical degrees-of-freedom: a tutorial},
  JOURNAL =      {J. Opt.},
  YEAR =         {2023},
  volume =       {25},
  pages =        {053502},
}

@ARTICLE{Harling25APLP,
  AUTHOR =       {M. Harling and C. Stevenson and K. C. Toussaint and A. F. Abouraddy},
  TITLE =        {Optical communications through highly scattering channels using the coherence-rank},
  JOURNAL =      {APL Photonics},
  YEAR =         {2025},
  volume =       {10},
  pages =        {076116},
}

@book{Saleh25book,
  AUTHOR =       {B. E. A. Saleh},
  TITLE =        {Quantum Photonics: Bimodes, Qubits, and Biphotons},
  YEAR =         {2025},
  publisher =    {Springer},
  address =      {},
}

@ARTICLE{Abouraddy19Optica,
  AUTHOR =       {A. F. Abouraddy and A. Dogariu and B. E. A. Saleh},
  TITLE =        {Comment on `Polarization coherence theorem'},
  JOURNAL =      {Optica},
  YEAR =         {2019},
  volume =       {6},
  pages =        {829-830},
}

@ARTICLE{Miller25Optica,
  AUTHOR =       {D. A. B. Miller and C. Roques-Carmes and C. G. Valdez and A. R. Kroo and M. Vlk and S. Fan and O. Solgaard},
  TITLE =        {Universal programmable and self-configuring optical filter},
  JOURNAL =      {Optica},
  YEAR =         {2025},
  volume =       {12},
  pages =        {1417-1426},
}

@ARTICLE{Mandel65RMP,
  AUTHOR =       {L. Mandel and E. Wolf},
  TITLE =        {Coherence properties of optical fields},
  JOURNAL =      {Rev. Mod. Phys.},
  YEAR =         {1965},
  volume =       {37},
  pages =        {231-287},
}

@ARTICLE{Gbur10PO,
  AUTHOR =       {G. Gbur and T. D. Visser},
  TITLE =        {The structure of partially coherent fields},
  JOURNAL =      {Prog. Opt.},
  YEAR =         {2010},
  volume =       {55},
  pages =        {285-341},
}

@ARTICLE{Korotkova20PO,
  AUTHOR =       {O. Korotkova and G. Gbur},
  TITLE =        {Applications of optical coherence theory},
  JOURNAL =      {Prog. Opt.},
  YEAR =         {2020},
  volume =       {65},
  pages =        {43-104},
}

@Book{Capmany20Book,
  AUTHOR =       {J. Capmany and D. P{\'e}rez},
  TITLE =        {Programmable Integrated Photonics},
  Publisher =    {Oxford Univ. Press},
  YEAR =         {2020},
  address =      {Oxford},
}

@ARTICLE{Abouraddy26AOP,
  AUTHOR =       {A. F. Abouraddy and B. E. A. Saleh},
  TITLE =        {Structured coherence: {A} modern perspective on optical coherence as a resource},
  JOURNAL =      {Adv. Opt. Photon.},
  YEAR =         {2026},
  volume =       {18},
  pages =        {775-895},
}

@ARTICLE{Abouraddy26OPN,
  AUTHOR =       {A. F. Abouraddy and M. Harling and A. Shiri and K. C. Toussaint},
  TITLE =        {Taking advantage of structured coherence},
  JOURNAL =      {Opt. Photon. News},
  YEAR =         {2026},
  volume =       {37},
  issue =        {7},
  pages =        {26-33},
}

@ARTICLE{Abouraddy26JOSAA2,
  AUTHOR =       {A. F. Abouraddy and B. E. A. Saleh},
  TITLE =        {Towards dense optical communications with partially coherent light: {II. M}ultimode {S}tokes communications},
  JOURNAL =      {arXiv:2611.15715},
  YEAR =         {2026},
  volume =       {},
  pages =        {},
}

@ARTICLE{Abouraddy26JOSAA1,
  AUTHOR =       {A. F. Abouraddy and B. E. A. Saleh},
  TITLE =        {Towards dense optical communications with partially coherent light: {I. B}imodal {S}tokes communications},
  JOURNAL =      {arXiv:2611.15701},
  YEAR =         {2026},
  volume =       {},
  pages =        {},
}

@ARTICLE{Hashemi26arxivTwoMode,
  AUTHOR =       {A. Hashemi and A. Shiri and B. E. A. Saleh and A. Blanco-Redondo and A. F. Abouraddy},
  TITLE =        {Programmable on-chip synthesis and reconstruction of partially coherent two-mode optical fields},
  JOURNAL =      {arXiv:2601.09802},
  YEAR =         {2026},
  volume =       {},
  pages =        {},
}

@ARTICLE{Hashemi26arxiv4Modes,
  AUTHOR =       {A. Hashemi and A. Shiri and B. E. A. Saleh and A. Blanco-Redondo and A. F. Abouraddy},
  TITLE =        {On-chip control of the coherence matrix of four-mode partially coherent light: rank, entropy, and modal Stokes parameters},
  JOURNAL =      {arXiv:2601.18797},
  YEAR =         {2026},
  volume =       {},
  pages =        {},
}

@ARTICLE{Hashemi26OL,
  AUTHOR =       {A. Hashemi and A. Shiri and B. E. A. Saleh and A. Blanco-Redondo and A. F. Abouraddy},
  TITLE =        {Single-shot on-chip measurement of the modal Stokes parameters},
  JOURNAL =      {Opt. Lett.},
  YEAR =         {2026},
  volume =       {51},
  pages =        {3489-3492},
}

@ARTICLE{Hashemi26LPR3modes,
  AUTHOR =       {A. Hashemi and A. Shiri and B. E. A. Saleh and A. Blanco-Redondo and A. F. Abouraddy},
  TITLE =        {On-chip measurement of the {S}tokes-{G}ell-{M}ann parameters for three-mode partially coherent light},
  JOURNAL =      {arXiv:2606.12233},
  YEAR =         {2026},
  volume =       {},
  pages =        {},
}

@ARTICLE{Mor26arxiv,
  AUTHOR =       {P.-A. Mor and A. R. Kroo and C. G. Valdez and M. {\v S}imi{\'c} and A. Karnieli and G. Cavicchioli and Z. Sun and V. Grimaldi and S. Fan and O. Solgaard and D. A. B. Miller and C. Roques-Carmes},
  TITLE =        {Separating partially coherent light},
  JOURNAL =      {	arXiv:2603.15517},
  YEAR =         {2026},
  volume =       {},
  pages =        {},
}

@ARTICLE{Kimura03PLA,
  AUTHOR =       {G. Kimura},
  TITLE =        {The {B}loch vector for {$N$}-level systems},
  JOURNAL =      {Phys. Lett. A},
  YEAR =         {2003},
  volume =       {314},
  pages =        {339-349},
}

@ARTICLE{Bertlmann08JPA,
  AUTHOR =       {R. A. Bertlmann and P. Krammer},
  TITLE =        {Bloch vectors for qudits},
  JOURNAL =      {J. Phys. A: Math. Theor.},
  YEAR =         {2008},
  volume =       {41},
  pages =        {235303},
}

@ARTICLE{Hashemi26Diagonalization,
  AUTHOR =       {A. Hashemi and A. Shiri and B. E. A. Saleh and A. Blanco-Redondo and A. F. Abouraddy},
  TITLE =        {Diagonalizing an optical coherence matrix via on-chip {S}tokes tomography},
  JOURNAL =      {arxiv},
  YEAR =         {2026},
  volume =       {},
  pages =        {},
}

@ARTICLE{Schwinger60PNAS,
  AUTHOR =       {J. Schwinger},
  TITLE =        {Unitary operator bases},
  JOURNAL =      {Proc. Natl. Acad. Sci.},
  YEAR =         {1960},
  volume =       {46},
  pages =        {570-579},
}

@ARTICLE{Falkoff51JOSA,
  AUTHOR =       {D. L. Falkoff and J. E. MacDonald},
  TITLE =        {On the {S}tokes parameters for polarized radiation},
  JOURNAL =      {J. Opt. Soc. Am.},
  YEAR =         {1951},
  volume =       {41},
  pages =        {861-862},
}

@ARTICLE{Fano54PR,
  AUTHOR =       {U. Fano},
  TITLE =        {A {S}tokes-parameter technique for the treatment of polarization in quantum mechanics},
  JOURNAL =      {Phys. Rev.},
  YEAR =         {1954},
  volume =       {93},
  pages =        {121-123},
}

@ARTICLE{Fano57RMP,
  AUTHOR =       {U. Fano},
  TITLE =        {Description of states in quantum mechanics by density matrix and operator techniques},
  JOURNAL =      {Rev. Mod. Phys.},
  YEAR =         {1957},
  volume =       {29},
  pages =        {74-93},
}

@ARTICLE{Hioe81PRL,
  AUTHOR =       {F. T. Hioe and J. H. Eberly},
  TITLE =        {{$N$}-Level coherence vector and higher conservation laws in quantum optics and quantum mechanics},
  JOURNAL =      {Phys. Rev. Lett.},
  YEAR =         {1981},
  volume =       {47},
  pages =        {838-841},
}

@ARTICLE{Siewert22JPC,
  AUTHOR =       {J. Siewert},
  TITLE =        {On orthogonal bases in the {H}ilbert-{S}chmidt space of matrices},
  JOURNAL =      {J. Phys. Commun.},
  YEAR =         {2022},
  volume =       {6},
  pages =        {055014},
}

@ARTICLE{Barakat87,
  AUTHOR =       {R. Barakat},
  TITLE =        {Statistics of the Stokes parameters},
  JOURNAL =      {J. Opt. Soc. Am. A},
  YEAR =         {1987},
  volume =       {4},
  pages =        {1256–1263},
}

@ARTICLE{Wang-Takeda26,
  AUTHOR =       {W. Wang and M. Takeda},
  TITLE =        {Construction of Stokes probability clouds from
the polarization matrices for thermal light and
polarization speckle},
  JOURNAL =      {Opt. Express},
  YEAR =         {2026},
  volume =       {34},
  pages =        {6312-6322},
}

@article{Rudnick2021RotatedStokes,
  author    = {Rudnick, L. and Katz, C. and Sebokolodi, L.},
  title     = {Polarization tomography with {S}tokes parameters},
  journal   = {Astrophys. J.},
  volume    = {908},
  number    = {1},
  pages     = {65},
  year      = {2021},
}

@article{SimonPoincareSphere,
  author    = {Simon, R. and Mukunda, N. and Sudarshan, E. C. G.},
  title     = {Polarization optics of the {P}oincar{\'e} sphere},
  journal   = {J. Opt. Soc. Am. A},
  volume    = {10},
  number    = {1},
  pages     = {95--109},
  year      = {1993},
}

@article{AzzamStokesReview,
  author    = {Azzam, R. M. A.},
  title     = {Stokes-vector and {M}ueller-matrix polarimetry},
  journal   = {J. Opt. Soc. Am. A},
  volume    = {33},
  number    = {7},
  pages     = {1396--1408},
  year      = {2016},
}

@ARTICLE{Shiri26SCommExp,
  AUTHOR =       {A. Shiri and A. Hashemi and M. Balasubramanian and B. E. A. Saleh and A. Blanco-Redondo and A. F. Abouraddy},
  TITLE =        {Secure {S}tokes communications with partially coherent light},
  JOURNAL =      {arXiv:},
  YEAR =         {2026},
  volume =       {},
  pages =        {},
}

@ARTICLE{Abouraddy27JOSAA3,
  AUTHOR =       {A. F. Abouraddy and B. E. A. Saleh},
  TITLE =        {Hilbert-Schmidt orthogonality for optical Stokes communications},
  JOURNAL =      {arXiv:},
  YEAR =         {2026},
  volume =       {},
  pages =        {},
}

@ARTICLE{Henry82IEEEJQE,
  AUTHOR =       {C. H. Henry},
  TITLE =        {Theory of the linewidth of semiconductor lasers},
  JOURNAL =      {IEEE J. Quant. Electron.},
  YEAR =         {1982},
  volume =       {18},
  pages =        {259-264},
}

\end{document}